\documentclass[aps,prb,reprint,superscriptaddress]{revtex4-2}

\usepackage{amsmath,amssymb,bm}
\usepackage{graphicx}
\usepackage{hyperref}
\usepackage{color}

\newcommand{\nl}{\nonumber \\}

\newcommand{\tS}{\mbox{\tiny S}}
\newcommand{\tB}{\mbox{\tiny B}}

\newcommand{\tL}{\mbox{\tiny L}}
\newcommand{\tR}{\mbox{\tiny R}}
\newcommand{\be}{\begin{equation}}
\newcommand{\ee}{\end{equation}}
\newcommand{\bsube}{\begin{subequations}}
\newcommand{\esube}{\end{subequations}}

\newcommand{\up}{\uparrow}
\newcommand{\down}{\downarrow}
\newcommand{\dg}{\dagger}
\newcommand{\Tr}{\operatorname{Tr}}

\newcommand{\Eq}[1]{Eq.~(\ref{#1})}

\newcommand{\Fig}[1]{Fig.~\ref{#1}}
\newcommand{\Sec}[1]{Sec.~\ref{#1}}

\begin{document}

\title{Local thermodynamics and population-inversion boundaries in a nonequilibrium quantum dot}

\author{Jinshuang Jin}\email{jsjin@hznu.edu.cn}
\affiliation{School of Physics, Hangzhou Normal University,
Hangzhou, Zhejiang 311121, China}
\author{Hong Mao} 
\affiliation{School of Physics, Hangzhou Normal University,
Hangzhou, Zhejiang 311121, China}

\date{\today}

\begin{abstract}
Building on the exact renormalized dynamics of generalized Fano--Anderson systems, we study an intrinsic local thermodynamic description of a spin-resolved quantum dot in a two-reservoir nonequilibrium steady state.  The local single-particle spectrum is calibrated from the retarded dynamics, while the stationary occupations identify the local intensive state parameters.  This separation makes population inversion, rather than the divergence of a fitted temperature, the natural microscopic indicator of the positive- to negative-temperature boundary.  We map the corresponding inversion boundary versus voltage bias, reservoir bandwidth, background temperature, and contact asymmetry.  Voltage driving produces inversion only when accompanied by sufficient energy-selective reservoir weighting: finite bandwidth promotes the inverted branch, whereas thermal broadening and the wide-band limit suppress it, and contact asymmetry provides an additional nonmonotonic control.  Analytical no-inversion results in the strict wide-band limit and under pure thermal driving with proportional spectra isolate the essential role of spectral selectivity.  The state-defined local pair then provides an intrinsic reference for future operational probe measurements.
\end{abstract}


\maketitle

\section{Introduction}
\label{sec:intro}

Assigning a temperature and a chemical potential to a nanoscale electronic system far from equilibrium is fundamentally more delicate than in global equilibrium.  In mesoscopic transport, this problem has motivated a long development of operational thermometry and voltage measurement based on weakly coupled probes, from the early voltage--temperature probe idea to modern thermoelectric and minimal-perturbation protocols~\cite{Eng811151,Jac12125120,Mea14035407,Ber14235438,Ye15205106,Sta16245403,Sha16155433,Ye16245105,Zha191}.  A particularly important lesson is that temperature and voltage generally form a coupled measurement problem: a floating thermoelectric probe determines them simultaneously by imposing vanishing particle and heat currents, and a population-inverted electronic distribution can correspond to a negative probe temperature~\cite{Sha16155433}.  Related analyses of local entropy and quantum-resonance effects further show that the thermodynamic interpretation of local intensive variables becomes nontrivial away from local equilibrium~\cite{Sta17092324,Zen21085411}.

A separate but closely related difficulty arises once the coupling to the environment is not perturbatively weak: one must specify which local or reduced Hamiltonian supplies the energy scale entering the thermodynamic description.  Hamiltonian-of-mean-force formulations, measurable nonequilibrium constructions, and more recent effective-Hamiltonian approaches all make clear that the reduced state and the thermodynamic energy operator are logically distinct pieces of information~\cite{Tal20041002,Str20050101,Ant23020307,Ant23115437,Yao24085114,Nev2533175}.  This point is especially relevant for a driven nanostructure, because a formal Gibbs representation of a finite-dimensional reduced density matrix does not by itself identify a physically calibrated temperature, chemical potential, and local spectrum.

In a related equilibrium study, we formulated this identifiability issue as a temperature--Hamiltonian ambiguity: a full-rank reduced Gibbs state fixes the dimensionless Gibbs generator but not, by itself, its separation into a physical local Hamiltonian and a temperature.  The ambiguity is resolved conditionally by identifying the local Hamiltonian from physical information independent of the stationary Gibbs parametrization before the temperature is inferred from the state~\cite{Jin26PRE}.  The present work extends that identifiability logic to a grand-canonical transport 
 nonequilibrium steady state (NESS), where both a local temperature and 
 a chemical potential must be determined relative to an independently calibrated spectrum.

For generalized Fano--Anderson systems, the exact reduced dynamics provides 
a nonperturbative route to that calibration.  In particular, Huang and 
Zhang formulated a renormalized quantum thermodynamics from the exact 
master equation and explicitly applied it to a spin-resolved quantum dot (QD) 
coupled to two reservoirs, calculating renormalized energy levels together 
with a renormalized temperature and chemical potential~\cite{Hua22023141}.  
The underlying nonequilibrium Green-function and exact-master-equation 
structure was established earlier for nanodevices~\cite{Jin10083013}.  
These works are therefore the direct theoretical starting point of the present study.

Our emphasis is instead on the identification problem posed by 
an open transport nonequilibrium steady state.  
The two leads are treated as macroscopic reservoirs whose 
distinct $(T_{\tL},\mu_{\tL})$ and $(T_{\tR},\mu_{\tR})$ 
remain externally imposed boundary conditions, so a stationary 
QD reduced state need not represent global equilibration.  
We first fix the local single-particle spectrum from the 
retarded sector of the exact dynamics and only afterwards 
infer the intensive pair $(T_{\tS},\mu_{\tS})$ from the 
stationary occupations.  In this sense the quantities 
studied below are intrinsic, state-defined parameters 
relative to an independently calibrated local spectrum.  
They are conceptually different from operational probe 
readings $(T_p,\mu_p)$, which sample energy-resolved 
transport and need not coincide with the intrinsic pair 
outside local equilibrium.  Establishing that comparison is a natural subsequent step.

Negative temperatures provide a useful setting in which these distinctions become sharp.  Negative local probe temperatures associated with population inversion have been analyzed in general thermoelectric-probe theory~\cite{Sha16155433}; negative dynamical temperatures also occur during transient exact open-system evolution~\cite{Ali2013500}; and steady-state thermodynamics with synthetically prepared negative-temperature baths has been explored separately~\cite{Ber24013318}.  The mechanism considered here is different.  Both electronic reservoirs remain at ordinary positive temperatures, while a stationary inversion of the QD occupations is generated by voltage driving together with finite-band, energy-selective reservoir weighting.

Recent work also illustrates the breadth of nonequilibrium fermionic thermodynamics surrounding this problem.  Strong-coupling and fast-driving thermodynamics has been formulated with mesoscopic leads and applied to noninteracting quantum dots~\cite{Lac23195117}; finite electronic reservoirs coupled through quantum dots have been described by self-consistent time-dependent temperature and chemical potential~\cite{Mat24205423}; non-Markovian fermionic master equations have been recast in terms of an effective time-dependent bath temperature~\cite{Lit25085103}; and nonequilibrium thermoelectric transport of Kondo-correlated or monitored interacting dots continues to be actively studied~\cite{Man25035445,Wer26013203}.  These developments motivate a controlled noninteracting reference problem in which the meaning of an intrinsic local pair and its relation to population inversion can be made fully explicit.

The central quantity in the present work is therefore not a large fitted temperature by itself, but the ordering of the two stationary spin occupations.  We introduce
\begin{equation}
\Delta n(\Gamma,V,W,T_0,\eta)
\equiv n_{\up}-n_{\down}
\label{eq:Delta_n_intro}
\end{equation}
as the microscopic diagnostic.  In the parameter region where the independently calibrated levels retain the ordering $\widetilde\varepsilon_{\up}>\widetilde\varepsilon_{\down}$, one has $\Delta n<0$ for normal ordering, $\Delta n>0$ for population inversion, and $\Delta n=0$ at $\beta_{\tS}=0$.  The zero set of $\Delta n$ defines a stationary population-inversion manifold.  A critical coupling is a one-dimensional cut through this manifold,
\begin{equation}
\Gamma_c=\Gamma_c(V,W,T_0,\eta),
\label{eq:Gammac_function_intro}
\end{equation}
whenever a finite positive root exists.  Here ``critical'' refers only to this occupation crossing: it is neither a thermodynamic phase transition nor the localized-bound-state threshold that can control thermalization breakdown in other open-system spectral models~\cite{Ali2013500}.

The numerical results show that voltage driving and finite-band spectral selectivity cooperate to produce the inverted branch.  Increasing the reservoir bandwidth or the background temperature suppresses inversion, whereas contact asymmetry provides an additional, generally nonmonotonic control through its redistribution of the energy-dependent reservoir weights.  At low bias, inversion survives only when sufficient spectral selectivity remains.  Two analytical limits sharpen this mechanism: inversion is excluded in the strict wide-band limit and under pure thermal driving with proportional reservoir spectra.  Thus the main advance beyond the established renormalized-thermodynamic framework is the identification and systematic characterization of a stationary NESS population-inversion boundary and its finite-band transport mechanism.

The remainder of the paper is organized as follows.  Section~\ref{sec:model} introduces the spin-resolved QD model and summarizes the exact nonequilibrium steady state, including the independently calibrated renormalized local spectrum and the stationary occupations.  Section~\ref{sec:state} formulates the grand-canonical state-identification problem for $(T_{\tS},\mu_{\tS})$, clarifies its relation to the equilibrium temperature--Hamiltonian ambiguity and to earlier renormalized-thermodynamic constructions, and discusses the resulting thermodynamic consistency.  Section~\ref{sec:manifold} then uses the occupation crossing as the microscopic criterion for population inversion, derives the exact critical-coupling equation and its weak-coupling boundary, and defines the corresponding inversion manifold.  Section~\ref{sec:voltage_landscape} maps this boundary under voltage driving as the bias, reservoir bandwidth, background temperature, and contact asymmetry are varied, including the low-bias finite-bandwidth regime, while Sec.~\ref{sec:nogo} establishes the strict wide-band and proportional-spectrum pure-thermal no-inversion limits that isolate the role of spectral selectivity.  Section~\ref{sec:summary} summarizes the main results and their implications for future operational-probe tests.  The Appendices provide the analytical retarded-pole calibration of the local spectrum, thermodynamic consistency and response identities of the fitted Gibbs family, and checks of energy-reference invariance, level alignment, and contact-reflection symmetry.

\section{Model and exact nonequilibrium steady state}
\label{sec:model}

\subsection{Model}

We consider a noninteracting spin-resolved QD coupled to two normal electronic reservoirs,
\begin{subequations}
\label{eq:Htot}
\begin{align}
H_{\rm tot}&=H_{\tS}+H_{\tB}+H_{\tS\tB},\\
H_{\tS}&=\sum_{\sigma=\up,\down}\varepsilon_{\sigma}
\hat a_{\sigma}^{\dg}\hat a_{\sigma},\\
H_{\tB}&=\sum_{\alpha=\tL,\tR}\sum_k
\varepsilon_{\alpha k}\hat c_{\alpha k}^{\dg}\hat c_{\alpha k},\\
H_{\tS\tB}&=\sum_{\alpha k\sigma}
\left(t_{\alpha\sigma k}\hat a_{\sigma}^{\dg}\hat c_{\alpha k}
+{\rm H.c.}\right).
\end{align}
\end{subequations}
The reservoirs are initially characterized by $(T_{\alpha},\mu_{\alpha})$ with Fermi functions
\begin{equation}
f_{\alpha}(\omega)=\frac{1}{e^{\beta_{\alpha}(\omega-\mu_{\alpha})}+1},
\qquad
\beta_{\alpha}=\frac{1}{k_{\tB}T_{\alpha}}.
\label{eq:fermi_lead}
\end{equation}
Both a voltage bias and a thermal bias are allowed.  We set $e=\hbar=1$.

Throughout this work the left and right electrodes are treated in the standard transport-reservoir limit: they are macroscopically large and their intensive parameters $(T_{\alpha},\mu_{\alpha})$ define externally imposed boundary distributions to leading order in the thermodynamic limit.  A large but finite electrode can of course acquire finite-size changes of its energy and particle number, and an entirely finite isolated $L+S+R$ composite may ultimately approach global equilibrium at sufficiently long times.  That closed-composite equilibration problem is distinct from the open transport NESS considered here, where different lead distributions can persist while the reduced QD state becomes stationary.  This distinction also separates the present transport-reservoir setting from finite-reservoir problems in which the reservoir temperature and chemical potential themselves are dynamical variables determined self-consistently~\cite{Mat24205423}.

The reservoir spectral density is
$\Gamma_{\alpha\sigma}(\omega)
=2\pi\sum_k |t_{\alpha\sigma k}|^2
\delta(\omega-\varepsilon_{\alpha k})$.
\label{eq:GammaDef}
When a concrete finite-band model is required, we use the Lorentzian form
\begin{equation}
\Gamma_{\alpha\sigma}(\omega)
=\frac{\Gamma_{\alpha\sigma}W_{\alpha}^2}
{(\omega-\mu_{\alpha})^2+W_{\alpha}^2}.
\label{eq:Lorentz}
\end{equation}
The corresponding retarded self-energy is
\begin{align}
\Sigma^r_{\alpha\sigma}(\omega)&=\int_{-\infty}^{\infty}\frac{d\omega'}{2\pi}
\frac{\Gamma_{\alpha\sigma}(\omega')}{\omega-\omega'+i0^+}
\nl&=\Lambda_{\alpha\sigma}(\omega)-\frac{i}{2}
\Gamma_{\alpha\sigma}(\omega),
\label{eq:selfenergy}
\end{align}
with
\begin{equation}
\Lambda_{\alpha\sigma}(\omega)
=\frac{\Gamma_{\alpha\sigma}W_{\alpha}}{2}
\frac{\omega-\mu_{\alpha}}
{(\omega-\mu_{\alpha})^2+W_{\alpha}^2}.
\label{eq:LambdaLorentz}
\end{equation}
With the convention in Eq.~\eqref{eq:Lorentz}, the Lorentzian band of lead $\alpha$ is centered at its electrochemical potential $\mu_\alpha$.  Consequently, at finite bandwidth a voltage bias changes not only the reservoir occupations through $f_\alpha(\omega)$ but also the retarded self-energy and hence the renormalized local spectrum.  This additional bias dependence disappears in the strict wide-band limit.

\subsection{Exact nonequilibrium steady state}

The exact reduced dynamics of this quadratic Fano--Anderson model has been established in Refs.~\cite{Hua22023141,Jin10083013}.  Ref.~\cite{Hua22023141} also applied the same framework to a spin-resolved QD coupled to two reservoirs and evaluated renormalized levels together with renormalized thermodynamic variables.  We take those exact dynamical relations as an established starting point and retain only the information needed for the present NESS state-identification problem.  Appendix~\ref{app:exactdynamics} does not rederive the exact master equation; instead, it gives the explicit finite-band Lorentzian pole construction used here to evaluate the retarded spectral calibration.  If $u_{\sigma}(t,t_0)$ is the exact retarded propagator, the long-time phase rate identifies the renormalized local level  
\begin{equation}
\widetilde\varepsilon_{\sigma}
\equiv-\lim_{t\to\infty}{\rm Im}\,\frac{\dot u_{\sigma}(t,t_0)}{u_{\sigma}(t,t_0)},
\label{eq:epsr}
\end{equation}
whenever the asymptotic limit exists.  In particular, the limit is well defined when the retarded dynamics possesses a unique asymptotically dominant decaying mode; for the Lorentzian finite-band model the corresponding complex-pole construction is given explicitly in Appendix~\ref{app:exactdynamics}.  We then define
\begin{equation}
H_{\tS}^{\rm loc}=\sum_{\sigma}\widetilde\varepsilon_{\sigma}\hat a_{\sigma}^{\dg}\hat a_{\sigma}.
\label{eq:Hloc}
\end{equation}
This local spectrum is determined independently of the stationary occupations.  That logical independence---rather than the existence of a renormalized spectrum itself---is the ingredient needed below to separate spectral calibration from state identification.  In the wide-band limit $\Lambda_{\alpha\sigma}\to0$ and $\widetilde\varepsilon_{\sigma}\to\varepsilon_{\sigma}$; finite bandwidth generates a genuine dispersive renormalization.

For the present spin-diagonal model the stationary ($t\to\infty$) one-body correlation matrix is diagonal,
$\overline{\bm n}=\mathrm{diag}(n_{\up},n_{\down})$,
and the exact Gaussian reduced state can be written as~\cite{Hua22023141,Jin10083013}
\begin{equation}
\rho_{\tS}
=\det(1-\overline{\bm n})
\exp\left[
\sum_{\sigma}\ln\frac{n_{\sigma}}{1-n_{\sigma}}
\hat a_{\sigma}^{\dg}\hat a_{\sigma}
\right].
\label{eq:rhoGaussian}
\end{equation}
In the exact reduced-dynamics formulation, the stationary occupation is the long-time equal-time correlation, $n_\sigma=\lim_{t\to\infty}v_\sigma(t)$, as established in Refs.~\cite{Hua22023141,Jin10083013}.  Equivalently, its steady-state nonequilibrium Green-function representation is
\bsube
\begin{equation}
n_{\sigma}
=\int_{-\infty}^{\infty}\frac{d\omega}{2\pi}
A_{\sigma}(\omega) f_{{\rm neq},\sigma}(\omega),
\label{eq:nsteady}
\end{equation}
with
\begin{equation}
f_{{\rm neq},\sigma}(\omega)
=\frac{\Gamma_{\tL\sigma}(\omega)f_{\tL}(\omega)
+\Gamma_{\tR\sigma}(\omega)f_{\tR}(\omega)}
{\Gamma_{\tL\sigma}(\omega)+\Gamma_{\tR\sigma}(\omega)}
\label{eq:fneq}
\end{equation}
and
\begin{equation}
A_{\sigma}(\omega)=
\frac{\Gamma_{\sigma}(\omega)}
{[\omega-\varepsilon_{\sigma}-\Lambda_{\sigma}(\omega)]^2
+[\Gamma_{\sigma}(\omega)/2]^2},
\label{eq:spectral}
\end{equation}
\esube
where $\Gamma_{\sigma}=\Gamma_{\tL\sigma}+\Gamma_{\tR\sigma}$ and $\Lambda_{\sigma}=\Lambda_{\tL\sigma}+\Lambda_{\tR\sigma}$.

Equation~\eqref{eq:fneq} already shows why stationarity is not equivalent to local equilibrium: for $T_{\tL}\neq T_{\tR}$ or $\mu_{\tL}\neq\mu_{\tR}$, $f_{{\rm neq},\sigma}(\omega)$ is generally not a Fermi function of one temperature and one chemical potential.  The distinction is also explicit in the stationary particle current \cite{Jin10083013},
\begin{equation}
I=\sum_{\sigma}\int_{-\infty}^{\infty}\frac{d\omega}{2\pi}\,
{\cal T}_{\sigma}(\omega)
\bigl[f_{\tL}(\omega)-f_{\tR}(\omega)\bigr],
\label{eq:current_landauer}
\end{equation}
where
\begin{equation}
{\cal T}_{\sigma}(\omega)=
\frac{\Gamma_{\tL\sigma}(\omega)\Gamma_{\tR\sigma}(\omega)}
{[\omega-\varepsilon_{\sigma}-\Lambda_{\sigma}(\omega)]^2
+[\Gamma_{\sigma}(\omega)/2]^2}.
\label{eq:transmission}
\end{equation}
Thus $\dot{\rho}_{\tS}=0$ is fully compatible with $I\neq0$.  A common equilibrium temperature and chemical potential for the QD and both leads would instead imply $f_{\tL}=f_{\tR}$ and hence zero transport current.  This simple observation is central to the interpretation of $(T_{\tS},\mu_{\tS})$ below: they are local reduced-state parameters of the QD, not replacement parameters for the two reservoir distributions.

\section{State-based identifiability of $T_{\tS}$ and $\mu_{\tS}$}
\label{sec:state}

\subsection{Independent local-energy calibration and two state constraints}

Let
$K_{\tS}\equiv-\ln\rho_{\tS}$
denote the dimensionless stationary Gibbs generator, with an irrelevant additive scalar understood.  A grand-canonical interpretation requires a factorization of the form
\begin{equation}
K_{\tS}=\beta_{\tS}
\bigl(H_{\tS}^{\rm loc}-\mu_{\tS}\hat N_{\tS}\bigr)+c\,\mathbb I.
\label{eq:gibbs_generator_factorization}
\end{equation}
The reduced state alone fixes $K_{\tS}$ but does not independently calibrate the energy scale in $H_{\tS}^{\rm loc}$.  Equation~\eqref{eq:Hloc} supplies the missing physical input from the retarded sector, independently of the stationary occupations.  Once $H_{\tS}^{\rm loc}$ is fixed in this way, the two nondegenerate spin levels provide two independent state constraints and the intensive pair becomes identifiable.

The factorization in Eq.~\eqref{eq:gibbs_generator_factorization} is the grand-canonical NESS counterpart of the equilibrium temperature--Hamiltonian identifiability problem discussed in Ref.~\cite{Jin26PRE}.  In the present setting, the independently calibrated local spectrum is fixed first and the stationary occupations then determine two intensive parameters, $\beta_{\tS}$ and $\mu_{\tS}$.  This construction should be viewed as a reorganization of the exact renormalized-dynamics framework rather than as an alternative exact theory.  Ref.~\cite{Hua22023141} already established the renormalized single-particle levels and the associated thermodynamic variables for the same class of fermionic open systems.  Here we isolate the logical order needed for state identifiability, which also makes the later comparison with operational thermoelectric probes conceptually sharp: such probes determine $(T_p,\mu_p)$ from current-balance conditions rather than from the two reduced occupations alone~\cite{Sha16155433,Ye16245105}.

Once $H_{\tS}^{\rm loc}$ has been fixed by Eq.~\eqref{eq:Hloc}, we ask whether the two stationary occupations can be represented by a common pair $(\beta_{\tS},\mu_{\tS})$,
\begin{equation}
n_{\sigma}
=\frac{1}{e^{\beta_{\tS}(\widetilde\varepsilon_{\sigma}-\mu_{\tS})}+1}.
\label{eq:FermiState}
\end{equation}
Define the occupation logits
\begin{equation}
\ell_{\sigma}\equiv
\ln\frac{1-n_{\sigma}}{n_{\sigma}}.
\label{eq:logit}
\end{equation}
For two nondegenerate local levels,
$\Delta\widetilde\varepsilon\equiv
\widetilde\varepsilon_{\up}-\widetilde\varepsilon_{\down}\neq0$,
Eq.~\eqref{eq:FermiState} gives the unique finite solution
\bsube\label{TSmuS0}
\begin{equation}
\beta_{\tS}
=\frac{\ell_{\up}-\ell_{\down}}
{\widetilde\varepsilon_{\up}-\widetilde\varepsilon_{\down}},
\label{eq:betaS}
\end{equation}
and
\begin{equation}
\mu_{\tS}
=\widetilde\varepsilon_{\sigma}-\frac{\ell_{\sigma}}{\beta_{\tS}}.
\label{eq:muS}
\end{equation}
\esube
The same $\mu_{\tS}$ follows from either spin channel by construction.

Note that for a single nondegenerate level, one occupation gives only
$\beta(\widetilde\varepsilon-\mu)
=\ln\frac{1- n}{ n}$.
The temperature and chemical potential therefore cannot be separately identified from the reduced occupation alone.  
The same obstruction occurs for two exactly degenerate levels.  
If $\widetilde\varepsilon_{\up}=\widetilde\varepsilon_{\down}$ and 
$ n_{\up}= n_{\down}$, only the combination $\beta(\widetilde\varepsilon-\mu)$ is fixed; 
if the two occupations are unequal, no common grand-canonical pair exists 
relative to the degenerate local Hamiltonian.  
Additional independent state information would then 
be required to determine both intensive parameters from the reduced state alone.  This state-identifiability obstruction should not be confused with operational measurability: a floating thermoelectric probe supplies two independent balance conditions and can, when a solution exists, return a unique operational pair even when a single reduced occupation does not determine an intrinsic pair~\cite{Sha16155433}.

\subsection{Thermodynamic consistency and grand-canonical interpretation}

The state-based pair is consistent with the conventional thermodynamic derivatives 
at fixed calibrated local spectrum.  
The internal energy and entropy are
\begin{subequations}
\label{eq:USN}
\begin{align}
U_{\tS}&=\Tr(H_{\tS}^{\rm loc} \rho_{\tS})
=\sum_{\sigma}\widetilde\varepsilon_{\sigma}n_{\sigma},\\
S_{\tS}&=-k_{\tB}\Tr(\rho_{\tS}\ln\rho_{\tS})
\nonumber\\
&=-k_{\tB}\sum_{\sigma}
\left[n_{\sigma}\ln n_{\sigma}
+(1- n_{\sigma})\ln(1- n_{\sigma})\right].
\end{align}
\end{subequations}
 The stationary mean particle number $N_{\tS}=\sum_{\sigma} n_{\sigma}$ is not 
 a conserved quantity of the open QD dynamics.  The derivative below refers 
 to a constrained variation at fixed $N_{\tS}$ and fixed local spectrum.  Direct differentiation gives
 \bsube\label{TsmuS}
\begin{equation}
T_{\tS}
=\left(\frac{\partial U_{\tS}}{\partial S_{\tS}}\right)_{H_{\tS}^{\rm loc},N_{\tS}}
=\frac{\widetilde\varepsilon_{\up}-\widetilde\varepsilon_{\down}}
{k_{\tB}\ln\!\left[
\dfrac{ n_{\down}(1- n_{\up})}
{ n_{\up}(1- n_{\down})}
\right]}.
\label{eq:Tderivative}
\end{equation}
 Likewise, with 
the local free energy $F_{\tS}=U_{\tS}-T_{\tS}S_{\tS}$, we have
\begin{equation}
\mu_{\tS}
=\left(\frac{\partial F_{\tS}}{\partial N_{\tS}}\right)_{H_{\tS}^{\rm loc},T_{\tS}}
=\widetilde\varepsilon_{\sigma}
-k_{\tB}T_{\tS}\ln\frac{1- n_{\sigma}}{ n_{\sigma}}.
\label{eq:muderivative}
\end{equation}
\esube
Equation~\eqref{TsmuS} is therefore consistent with Eq.~\eqref{TSmuS0}.
Thus the state-based construction and the thermodynamic-derivative construction coincide for this two-mode Gibbs family.  In particular, once the same renormalized local spectrum is adopted, Eqs.~\eqref{eq:Tderivative} and \eqref{eq:muderivative} are equivalent to the renormalized temperature and chemical-potential definitions used for the noninteracting fermionic example of Ref.~\cite{Hua22023141}.  This mathematical equivalence should be separated from the physical interpretation of the steady state: in the present transport setting the local pair characterizes the QD reduced state, whereas the two macroscopic lead distributions remain distinct boundary conditions.  The equivalence is therefore a consistency property of the fitted local Gibbs family and does not by itself establish local or global equilibrium.  This restriction is important because, for a generic nonequilibrium fermionic distribution, local temperature and chemical potential cannot in general be identified with unrestricted entropy derivatives away from local equilibrium~\cite{Sta17092324}; the derivatives above refer specifically to constrained variations within the fitted two-parameter Gibbs family at fixed calibrated spectrum.

When the finite pair exists, Eq.~\eqref{eq:rhoGaussian} becomes
\bsube
\begin{equation}
\rho_{\tS}
=\frac{e^{-\beta_{\tS}(H_{\tS}^{\rm loc}-\mu_{\tS}\hat N_{\tS})}}
{Z_{\tS}},
\qquad
\hat N_{\tS}=\sum_{\sigma}\hat a_{\sigma}^{\dg}\hat a_{\sigma},
\label{eq:rhoGibbs}
\end{equation}
with the local grand partition function
\begin{equation}
Z_{\tS}=\prod_{\sigma}
\left[1+e^{-\beta_{\tS}(\widetilde\varepsilon_{\sigma}-\mu_{\tS})}\right]
=\frac{1}{(1- n_{\up})(1- n_{\down})}.
\label{eq:ZS}
\end{equation}
\esube
For the two-mode noninteracting state, Eq.~\eqref{eq:rhoGibbs} is an exact representation identity once Eqs.~\eqref{eq:betaS} and \eqref{eq:muS} are used.  It is therefore useful as a state parametrization, but it is \emph{not} by itself evidence that the full nonequilibrium electronic environment is described by one Fermi distribution.  The latter, stronger statement requires an independent operational test and is not assumed in the present state-based analysis.  Additional thermodynamic identities and the corresponding local response functions at fixed calibrated spectrum are summarized in Appendix~\ref{app:thermo_checks}.

The local construction above should also be distinguished from a Hamiltonian-of-mean-force (HMF) assignment.  For a composite in global equilibrium at a single inverse temperature $\beta$, the exact reduced equilibrium state may be written as
$\rho_{\tS}^{\rm eq}=\frac{e^{-\beta H_{\rm MF}(\beta)}}{Z_{\rm MF}}$,
where $H_{\rm MF}$ generally depends on the bath temperature~\cite{Tal20041002,Str20050101}.  This equilibrium construction differs from the present assignment in both logic and setting: here $H_{\tS}^{\rm loc}$ is fixed first by the retarded spectral dynamics, and the stationary reduced state then determines $(T_{\tS},\mu_{\tS})$ relative to that spectrum.

The choice of a reduced or effective Hamiltonian remains an active issue in strong-coupling thermodynamics, with complementary effective-Hamiltonian, exact reduced-Hamiltonian, and energy-consistency constructions~\cite{Ant23020307,Ant23115437,Yao24085114,Nev2533175}.  Our choice is deliberately tied to the retarded spectral sector and is applied to a two-reservoir NESS for which no single bath temperature or chemical potential characterizes the environment.  Thus $(H_{\tS}^{\rm loc},T_{\tS},\mu_{\tS})$ should be viewed as an intrinsic local-state description of the driven QD rather than as an HMF parametrization of a globally equilibrated composite.


\section{Population-inversion criterion and critical coupling}
\label{sec:manifold}

\subsection{Occupation crossing as the primary diagnostic}

Equations~\eqref{eq:betaS} and \eqref{eq:muS} show that the sign of the local inverse temperature is determined by two independent ingredients: the ordering of the occupations and the ordering of the calibrated local levels.  We focus on the region in which
\begin{equation}
\Delta\widetilde\varepsilon
\equiv\widetilde\varepsilon_{\up}-\widetilde\varepsilon_{\down}>0,
\label{eq:positive_level_ordering}
\end{equation}
is verified explicitly along the representative critical trajectories below.  Since the logit $\ell(n)=\ln[(1-n)/n]$ is strictly decreasing in $n$,
\begin{align}
\Delta n<0 &\Longleftrightarrow \beta_{\tS}>0,\nonumber\\
\Delta n>0 &\Longleftrightarrow \beta_{\tS}<0.
\label{eq:ordering_sign}
\end{align}
Thus population inversion is the microscopic origin of the negative-$T_{\tS}$ branch.  A general connection between population inversion and negative temperatures also appears in floating thermoelectric-probe theory~\cite{Sha16155433}; the distinction here is that the sign of $T_{\tS}$ is inferred intrinsically from the reduced QD state relative to the independently calibrated spectrum, without introducing a probe.

There is an important singular limit.  If $\ell_{\up}=\ell_{\down}$ while $\Delta\widetilde\varepsilon\neq0$, Eq.~\eqref{eq:betaS} gives $\beta_{\tS}=0$.  A regular finite-$\mu_{\tS}$ infinite-temperature state additionally requires $n_{\up}=n_{\down}=1/2$.  Equal occupations different from $1/2$ correspond instead to a singular joint limit in which $\beta_{\tS}\to0$ and $\mu_{\tS}$ diverges while $\beta_{\tS}\mu_{\tS}$ remains finite.

The critical condition is therefore
\begin{align}
\beta_{\tS}(\Gamma_c)=0
\quad\Longleftrightarrow\quad
\ell_{\up}(\Gamma_c)&=\ell_{\down}(\Gamma_c)
\nonumber\\
&\Updownarrow
\nonumber\\
n_{\up}(\Gamma_c)&=n_{\down}(\Gamma_c)\equiv  n_c.
\label{eq:critical_occupation}
\end{align}
Here, we define the common \emph{critical filling} $n_c$ at any nondegenerate crossing.
We emphasize that $\Gamma_c$ is not a localization threshold for the formation of a dissipationless bound state.  Such bound-state critical couplings can control loss of thermalization and persistent memory in other open-system spectral models~\cite{Ali2013500}.  The present $\Gamma_c$ is instead defined solely by a stationary occupation crossing.  Likewise, the negative-temperature branch differs from steady-state constructions based on an externally synthesized negative-temperature bath~\cite{Ber24013318}: both reservoirs here remain at positive temperature, and inversion is generated internally by driven finite-band spectral weighting.

The value of $n_c$ does not locate the crossing, but it characterizes the nature of the $\beta_{\tS}\to0$ limit.  Writing $\ell_c=\ln[(1-n_c)/n_c]$, one sees from Eq.~\eqref{eq:muS} that $n_c\neq1/2$ implies a singular joint limit in which $|\mu_{\tS}|\to\infty$ while $\beta_{\tS}\mu_{\tS}$ remains finite.  Only the special case $n_c=1/2$ can approach a regular finite-$\mu_{\tS}$ infinite-temperature state.  This distinction will be useful below when comparing temperature and contact-asymmetry cuts.

The crossing of the occupations is numerically preferable to locating the pole of $T_{\tS}$ and remains the primary diagnostic throughout this work.  A large value of $|T_{\tS}|$ by itself is not a criterion for proximity to population inversion because the ratio
$\frac{T_{\tS}}{T_0}
=\frac{\Delta\widetilde\varepsilon}
{T_0(\ell_{\up}-\ell_{\down})}$
can also become large through a strong variation of the renormalized level splitting.

\subsection{Pure voltage driving and the critical-coupling equation}
\label{sec:voltage_general}

We now specialize to the pure-voltage protocol used for the critical-coupling analysis.  
We consider pure voltage driving with $T_{\tL}=T_{\tR}=T_0$ and 
\begin{equation}
\mu_{\tL}=a,
\qquad
\mu_{\tR}=-a,
\qquad
a\equiv V/2.
\label{eq:symmetric_bias}
\end{equation}
The left--right couplings are parameterized as
\begin{equation}
\Gamma_{\tL\sigma}=\eta\Gamma,
\qquad
\Gamma_{\tR\sigma}=(1-\eta)\Gamma,
\qquad
0\leq\eta\leq1,
\label{eq:eta_couplings_main}
\end{equation}
and the two reservoirs have the same Lorentzian bandwidth,
$W_{\tL}=W_{\tR}=W$.  The endpoints $\eta=0$ and $1$ are useful 
limiting checks but correspond to a single connected reservoir 
rather than a genuine two-terminal NESS.  
Thus $V$ is the voltage bias, $W$ is the common reservoir bandwidth, $T_0$ is the common reservoir temperature, and $\eta$ specifies the contact asymmetry.  For this symmetric voltage drop, the mean electrochemical potential is $\mu_0\equiv(\mu_{\tL}+\mu_{\tR})/2=0$, and we write $\beta_0\equiv1/(k_{\tB}T_0)$.

For convenience, we also introduce
\begin{subequations}
\label{eq:GLdefs}
\begin{align}
h_{\alpha}(\omega)&=\frac{W^2}{(\omega-\mu_{\alpha})^2+W^2},\\
G_{\eta}(\omega)&=\eta h_{\tL}(\omega)+(1-\eta)h_{\tR}(\omega),\\
L_{\eta}(\omega)&=\frac{\eta h_{\tL}(\omega)(\omega-a)
+(1-\eta)h_{\tR}(\omega)(\omega+a)}{2W}.
\end{align}
\end{subequations}
Then
\Eq{eq:fneq} becomes
\begin{equation}
f_{\rm neq}(\omega)=
\frac{\eta h_{\tL}(\omega)f_{\tL}(\omega)
+(1-\eta)h_{\tR}(\omega)f_{\tR}(\omega)}
{G_{\eta}(\omega)},
\label{eq:fneq_eta_voltage}
\end{equation}
and the occupation in \Eq{eq:nsteady} can be recast as
\begin{equation}
 n_{\sigma}
=\int_{-\infty}^{\infty}\frac{d\omega}{2\pi}
\frac{\Gamma G_{\eta}(\omega)f_{\rm neq}(\omega)}
{D_{\sigma,\eta}(\omega,\Gamma)}.
\label{eq:ncritical_eta}
\end{equation}
where we define
\begin{equation*}
D_{\sigma,\eta}(\omega,\Gamma)
=\left[\omega-\varepsilon_{\sigma}-\Gamma L_{\eta}(\omega)\right]^2
+\left[\frac{\Gamma G_{\eta}(\omega)}{2}\right]^2.
\label{eq:Dcritical_eta}
\end{equation*}
%
With $\Delta\varepsilon=\varepsilon_{\up}-\varepsilon_{\down}$
and $\varepsilon_0=(\varepsilon_{\up}+\varepsilon_{\down})/2$,
the condition $\Delta n=0$ can be written as the exact one-dimensional equation
\begin{equation}
F(\Gamma_c;\mathbf p)
\!\equiv\!\!
\int_{-\infty}^{\infty}\!\!d\omega
\frac{G_{\eta}f_{\rm neq}
[\omega\!-\!\varepsilon_0\!-\!\Gamma_c L_{\eta}]}
{D_{\up,\eta}(\omega,\Gamma_c)D_{\down,\eta}(\omega,\Gamma_c)}
\!=\!0,
\label{eq:Gammac_implicit}
\end{equation}
where $\mathbf p\equiv(\Delta\varepsilon,\varepsilon_0,V,W,T_0,\eta)$,
the frequency arguments of $G_{\eta}$, $f_{\rm neq}$, and $L_{\eta}$ have been suppressed in the numerator.  Equation~\eqref{eq:Gammac_implicit} is the central scalar equation used below to locate the critical coupling.

Accordingly, for a fixed dot spectrum and fixed driving and spectral parameters,
\begin{equation}
\boxed{\Gamma_c=\Gamma_c(\varepsilon_0,\Delta\varepsilon; V,W,T_0,\eta)},
\label{eq:Gammac_general}
\end{equation}
whenever a finite positive root exists.  
For the fixed dot levels used below, this reduces to the four-parameter dependence $\Gamma_c(V,W,T_0,\eta)$.  The explicit dependence on $\varepsilon_0$ and $\Delta\varepsilon$ is retained because the critical condition can depend on the physical alignment of the QD spectrum with the reservoir chemical-potential window as well as on the spin-level splitting.  Their roles, together with the invariance under a uniform shift of the energy origin, are examined explicitly in Appendix~\ref{app:alignment}.  Exchanging the two reservoirs gives
\begin{equation}
\Gamma_c(V,W,T_0,\eta)
=\Gamma_c(-V,W,T_0,1-\eta),
\label{eq:eta_voltage_symmetry}
\end{equation}
which is a relabeling symmetry and does not, in general, imply an $\eta\leftrightarrow1-\eta$ symmetry at fixed signed $V$.

For a fixed QD spectrum, the critical manifold can now be defined as:
\begin{equation}
\mathcal C
\!=\!\Bigl\{\!(\Gamma,V,W,T_0,\eta)\!:\!
F(\Gamma;\mathbf p)\!=\!0,
\Delta\widetilde\varepsilon\!\neq\!0\!\Bigr\}.
\label{eq:critical_manifold}
\end{equation}
The nondegeneracy condition excludes a zero of $\Delta n$ caused by a collapse of the calibrated local level splitting.  For fixed $(V,W,T_0,\eta)$, the intersection of $\mathcal C$ with the $\Gamma$ axis gives one or more roots $\Gamma_c^{(j)}$.  The parameter ranges studied below display at most one finite root; the notation $\Gamma_c$ is used in that case.

\subsection{Generalized weak-coupling inversion boundary}
\label{sec:weak_boundary}

The weak-coupling boundary is particularly informative because a finite-$\Gamma_c$ branch can terminate when the crossing reaches $\Gamma_c\to0^+$.  At strictly zero coupling the dot is isolated and retains initial-state information; all statements below refer to the reservoir-selected open-system limit $\Gamma\to0^+$.  In that limit $\Lambda_{\sigma}=\mathcal O(\Gamma)$, $A_{\sigma}(\omega)\to2\pi\delta(\omega-\varepsilon_{\sigma})$, and the occupation \Eq{eq:nsteady} becomes
\begin{equation}
 n_{\sigma}^{(0)}(V,W,T_0,\eta)
\equiv\lim_{\Gamma\to0^+} n_{\sigma}
=f_{\rm neq}(\varepsilon_{\sigma}).
\label{eq:nweak_general}
\end{equation}
The sign of
\begin{equation}
\Phi_0(V,W,T_0,\eta)
\equiv n_{\up}^{(0)}- n_{\down}^{(0)}
\label{eq:Phi0}
\end{equation}
therefore specifies whether the reservoir-selected weak-coupling state is normally 
ordered or population inverted.  The surface $\Phi_0=0$ is the weak-coupling boundary of the full inversion manifold $\mathcal C$.

For the symmetric voltage drop, let $x=W^2$ and define
\begin{subequations}
\begin{align}
A_{\sigma}&=(\varepsilon_{\sigma}-a)^2,
\qquad
B_{\sigma}=(\varepsilon_{\sigma}+a)^2,\\
s_{\sigma}&=\eta f_{\tL\sigma}+(1-\eta)f_{\tR\sigma},\\
b_{\sigma}&=\eta B_{\sigma}+(1-\eta)A_{\sigma},\\
q_{\sigma}&=\eta f_{\tL\sigma}B_{\sigma}
+(1-\eta)f_{\tR\sigma}A_{\sigma},
\end{align}
\label{eq:weak_coeffs_general}
\end{subequations}
where $f_{\alpha\sigma}=f_{\alpha}(\varepsilon_{\sigma})$.  
Equation~\eqref{eq:nweak_general} together with \Eq{eq:fneq_eta_voltage} reduces to
\begin{equation}
 n_{\sigma}^{(0)}(x)
=\frac{s_{\sigma}x+q_{\sigma}}{x+b_{\sigma}}.
\label{eq:nweak_rational_general}
\end{equation}
Consequently, the weak-coupling inversion boundary $\Phi_0=0$ is determined by
\begin{equation}
\mathcal A_W x^2+\mathcal B_Wx+\mathcal C_W=0,
\qquad x=W^2,
\label{eq:Wstar_quadratic_general}
\end{equation}
with
\begin{subequations}
\begin{align}
\mathcal A_W&=s_{\up}-s_{\down},\\
\mathcal B_W&=s_{\up}b_{\down}+q_{\up}
-s_{\down}b_{\up}-q_{\down},\\
\mathcal C_W&=q_{\up}b_{\down}-q_{\down}b_{\up}.
\end{align}
\label{eq:ABC_general}
\end{subequations}
Positive real roots of Eq.~\eqref{eq:Wstar_quadratic_general} define bandwidth endpoints $W_*(V,T_0,\eta)$ of the weak-coupling inversion region.  At fixed $(V,W,T_0)$ the same condition can instead be solved for an asymmetry threshold $\eta_*$, and at fixed $(W,T_0,\eta)$ it can be solved for a weak-coupling voltage threshold.  These are not independent phenomena but different cuts through the same surface $\Phi_0=0$.

For the symmetric benchmark $T_0=0.5$, $V=8$, and $\eta=1/2$, Eq.~\eqref{eq:Wstar_quadratic_general} 
leads to the terminal bandwidth
$W_*=60.74443$. 
This analytic boundary provides the terminal curves against which the numerical critical landscapes below are checked.  Importantly, $\Phi_0=0$ identifies only the weak-coupling endpoint of a finite-$\Gamma$ branch; it is not, by itself, a sufficient condition for the existence of a crossing at finite $\Gamma$.

\begin{figure}[t]
\centering
\includegraphics[width=0.45\textwidth]{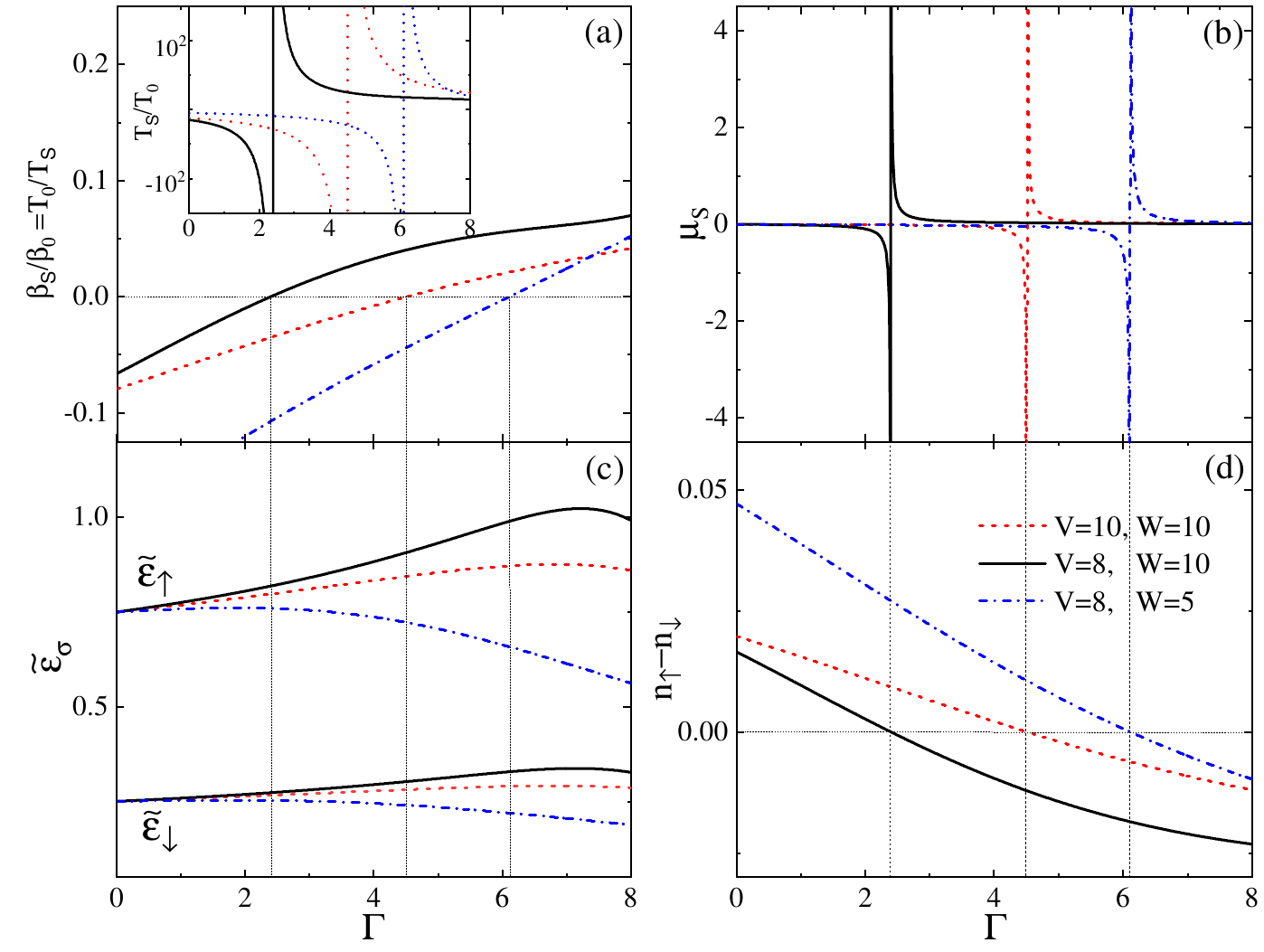}
\caption{Representative high-bias trajectories for $T_{\tL}=T_{\tR}=T_0=0.5$, $\mu_0=0$, and symmetric contacts $\eta=1/2$.  The solid black, dashed red, and dotted blue curves correspond to $(V,W)=(8,10)$, $(10,10)$, and $(8,5)$, respectively.  (a) $\beta_{\tS}/\beta_0=T_0/T_{\tS}$ versus $\Gamma$; the inset shows $T_{\tS}/T_0$.  (b) State-defined chemical potential $\mu_{\tS}$.  (c) Independently calibrated renormalized local levels, normalized by the corresponding bare levels.  (d) Occupation difference $ n_{\up}- n_{\down}$.  The vertical markers identify the corresponding occupation crossings $\Gamma_c$.}
\label{fig:voltage_compare}
\end{figure}

\section{Voltage-driven critical landscapes}
\label{sec:voltage_landscape}

The present discussion focuses on the regime 
$\mu_{\tL}>\varepsilon_\sigma>\mu_{\tR}$.
Numerically, 
we set $k_{\tB}=1$,  
$\varepsilon_{\up}=0.75$, and $\varepsilon_{\down}=0.25$, 
unless stated otherwise.  
We use the occupation crossing $\Delta n=0$ to locate $\Gamma_c$
 and independently monitor $\Delta\widetilde\varepsilon$ to 
 exclude an accidental level degeneracy.  The discussion begins 
 with representative high-bias trajectories and then organizes 
 the four control parameters into the two maps $\Gamma_c(V,W)$ and $\Gamma_c(T_0,\eta)$.

\subsection{Representative high-bias trajectories}
\label{sec:benchmark_voltage}

Figure~\ref{fig:voltage_compare} shows three representative high-bias trajectories at $T_0=0.5$ and $\eta=1/2$.  For the reference case $V=8$ and $W=10$, the occupation crossing occurs at
\begin{equation*}
\Gamma_c=2.39723,
\qquad
n_c\simeq0.50054,
\end{equation*}
with a finite renormalized level splitting at the crossing.  Hence the sign change of $\beta_{\tS}$ is occupation driven rather than caused by a collapse of the local spectrum.

Increasing the voltage to $V=10$ at the same bandwidth shifts the crossing to
\begin{equation*}
\Gamma_c(V=10,W=10)\simeq4.51409,
\qquad
n_c\simeq0.50033,
\end{equation*}
whereas narrowing the band to $W=5$ at $V=8$ pushes it further to
\begin{equation*}
\Gamma_c(V=8,W=5)\simeq6.11528,
\qquad
n_c\simeq0.50090.
\end{equation*}
Thus, for all three symmetric-contact high-bias trajectories, the critical filling remains very close to one half, even though the critical coupling varies substantially with voltage and bandwidth.  Stronger voltage driving and stronger finite-band energy selectivity therefore extend the inverted branch to larger dot--lead coupling without appreciably shifting the critical filling away from half filling.

The four panels separate the state-defined thermodynamic singularity from the local spectral dynamics.  In Fig.~\ref{fig:voltage_compare}(a), $\beta_{\tS}$ crosses zero and $T_{\tS}$ diverges at the occupation crossing.  The corresponding $\mu_{\tS}$ in Fig.~\ref{fig:voltage_compare}(b) varies sharply because the crossing is generally a singular joint limit.  The renormalized levels in Fig.~\ref{fig:voltage_compare}(c) remain smooth and nondegenerate, whereas Fig.~\ref{fig:voltage_compare}(d) shows directly that the zero of $ n_{\up}- n_{\down}$ coincides with the sign change of $\beta_{\tS}$.

\begin{figure}[t]
\centering
\includegraphics[width=0.45\textwidth]{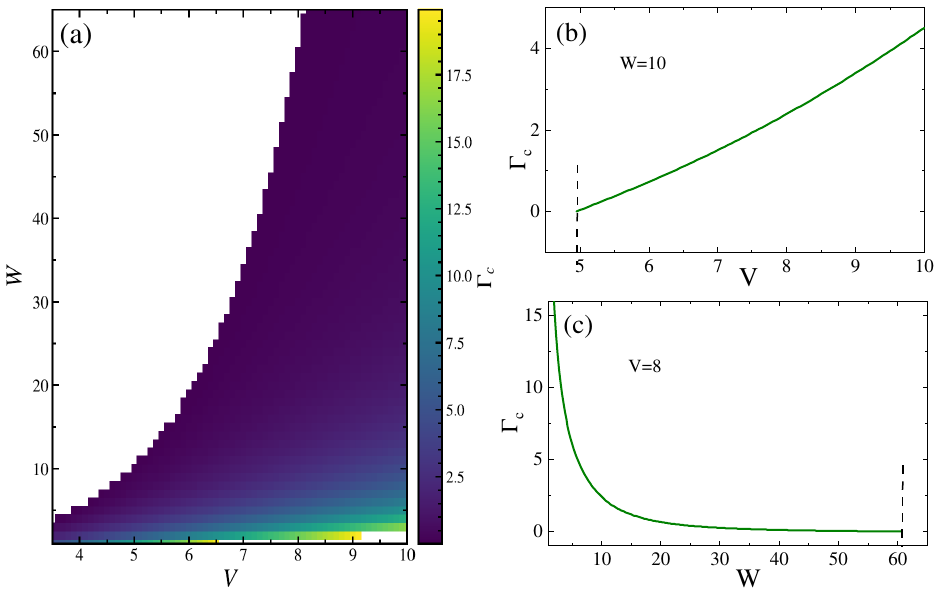}
\caption{Driving--bandwidth critical landscape for $T_0=0.5$ and symmetric contacts $\eta=1/2$.  (a) $\Gamma_c(V,W)$ in the range $3.5\le V\le10$ and $1\le W\le65$; only finite positive roots obtained in the numerical search window are colored.  (b) $\Gamma_c$ versus $V$ at $W=10$.  The dashed marker indicates the weak-coupling onset $V_*\simeq4.93936$.  (c) $\Gamma_c$ versus $W$ at $V=8$.  The dashed marker indicates the terminal bandwidth $W_*=60.74443$, where the finite-$\Gamma_c$ branch reaches $\Gamma_c\to0^+$.}
\label{fig:VWmap}
\end{figure}

\subsection{Driving--bandwidth landscape $\Gamma_c(V,W)$}
\label{sec:VW_map}

The representative trajectories are cuts through a two-dimensional 
driving--bandwidth landscape.  For $T_0=0.5$ and symmetric contacts, 
Fig.~\ref{fig:VWmap}(a) maps the finite positive root of 
Eq.~\eqref{eq:Gammac_implicit} over the $(V,W)$ plane.  Only 
parameter points for which a finite root is obtained within the 
numerical search window are colored; uncolored regions are not 
extrapolated.  The map highlights two competing trends: 
increasing $V$ strengthens the nonequilibrium drive, whereas 
increasing $W$ weakens the energy selectivity of the Lorentzian 
reservoirs and drives the system toward the wide-band no-inversion limit
as established below in \Sec{sec:wbl_main}.

At fixed $W=10$, Fig.~\ref{fig:VWmap}(b) shows that the finite critical branch emerges from the weak-coupling boundary at
\begin{equation*}
V_*(W=10,T_0=0.5,\eta=1/2)
\simeq4.93936.
\end{equation*}
Above this threshold, $\Gamma_c$ increases strongly with voltage over the displayed interval, reaching $\Gamma_c\simeq2.39723$ at $V=8$ and $4.51409$ at $V=10$.  At fixed $V=8$, Fig.~\ref{fig:VWmap}(c) shows the complementary bandwidth dependence: the finite branch decreases continuously toward
\begin{equation*}
W_*=60.74443,
\qquad
\Gamma_c\to0^+,
\end{equation*}
in agreement with the weak-coupling criterion derived above.  Representative values are $\Gamma_c\simeq6.11528$ at $W=5$, $2.39723$ at $W=10$, and $0.656259$ at $W=20$.  For very narrow bands the crossing can move beyond the displayed numerical $\Gamma$ range; such points are left uncolored rather than being interpreted as a no-crossing theorem.

\begin{figure}[t]
\centering
\includegraphics[width=0.45\textwidth]{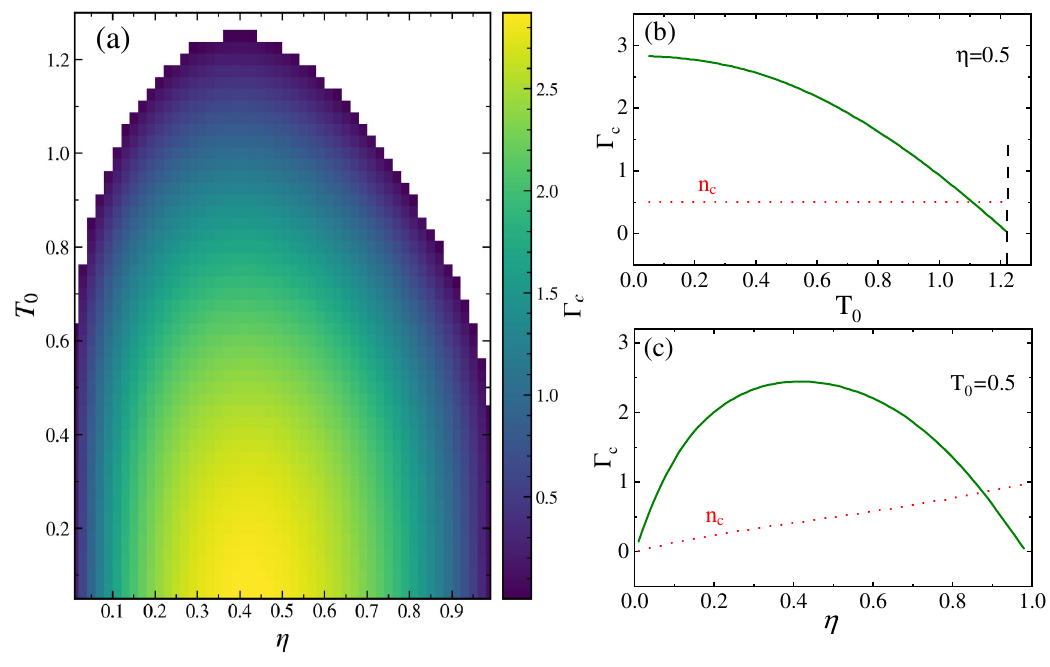}
\caption{Temperature--contact critical landscape at fixed $V=8$ and $W=10$.  (a) $\Gamma_c(T_0,\eta)$, with $\eta$ on the horizontal axis and $T_0$ on the vertical axis; uncolored regions have no finite root assigned in the displayed calculation.  (b) $\Gamma_c$ versus $T_0$ at $\eta=1/2$.  The dashed marker denotes $T_0^*\simeq1.22732$.  (c) $\Gamma_c$ versus $\eta$ at $T_0=0.5$, showing the nonmonotonic contact-asymmetry dependence and a maximum near $\eta\simeq0.42$.}
\label{fig:T0etamap}
\end{figure}

\subsection{Thermal smearing and contact competition}
\label{sec:T0_eta_landscape}

The remaining two controls act differently: the background temperature $T_0$ 
enters the Fermi distributions and therefore thermally smears 
the energy-selective occupation imbalance, while $\eta$ changes 
the relative injection and extraction weights of the two reservoirs.  
Figure~\ref{fig:T0etamap}(a) displays the resulting $\Gamma_c(T_0,\eta)$ 
landscape at fixed $V=8$ and $W=10$.

Along the symmetric-contact cut $\eta=1/2$, Fig.~\ref{fig:T0etamap}(b) shows a monotonic 
suppression of the critical coupling as the temperature increases.
The branch terminates at
$T_0^*(V=8,W=10,\eta=1/2)
\simeq1.22732$.
 Thus thermal broadening primarily reduces the coupling scale over which inversion survives.
 For the present parameter regime, the inverted branch is favored when the thermal broadening scale remains small compared with the applied bias, as further illustrated by the low-bias results in \Sec{sec:lowbias_contrast}.

The contact-asymmetry cut at $T_0=0.5$, Fig.~\ref{fig:T0etamap}(c), is qualitatively different.  The critical coupling is nonmonotonic and reaches its largest sampled value
\begin{equation*}
\Gamma_c^{\rm max}\simeq2.44719
\quad\text{near}\quad \eta\simeq0.42,
\label{eq:eta_max_numeric}
\end{equation*}
rather than at exactly symmetric contacts.  This behavior reflects an optimal competition between the high- and low-chemical-potential reservoirs, together with finite-band spectral broadening and dispersive renormalization.  The weak-coupling inverted branch disappears near the right-contact endpoint at $\eta_+^*\simeq0.98516$; by symmetry under simultaneous $V\to -V$ and $\eta\to1-\eta$, the two one-reservoir limits remain equilibrium-like checks rather than generic transport inversion points.

The critical filling defined in \Eq{eq:critical_occupation} provides a useful secondary diagnostic without requiring an additional main figure.  Along the symmetric-contact temperature cut, $n_c$ stays extremely close to half filling, varying only from about $0.50043$ at low temperature to $0.50067$ near the terminal branch, see the dashed curve in \Fig{fig:T0etamap}(b).  
In contrast, contact asymmetry strongly redistributes the critical occupation: representative values are $n_c\simeq0.134$ at $\eta=0.1$, and $0.883$ at $\eta=0.9$, see the dashed curve in \Fig{fig:T0etamap}(c).  Hence $T_0$ mainly controls the robustness scale $\Gamma_c$, whereas $\eta$ controls both $\Gamma_c$ and the critical filling that governs the strength and sign structure of the $\mu_{\tS}$ singularity.

A stronger and particularly useful symmetry emerges when the QD spectrum is particle--hole symmetric with respect to the chosen energy origin,
\begin{equation}
\varepsilon_0=0,
\qquad
\varepsilon_{\up}=-\varepsilon_{\down},
\label{eq:PH_spectrum}
\end{equation}
and the voltage-driven reservoirs have equal temperatures and equal bandwidths, with $\mu_{\tL}=+V/2$ and $\mu_{\tR}=-V/2$.  
We have
\begin{equation}
 n_{\sigma}(\Gamma,1-\eta)=1- n_{\bar\sigma}(\Gamma,\eta),
\label{eq:occupation_eta_symmetry}
\end{equation}
where $\bar\sigma$ denotes the spin opposite to $\sigma$.  Therefore $\Delta n(\Gamma,1-\eta)=\Delta n(\Gamma,\eta)$, and every finite critical root obeys the exact relation
\begin{equation}
\boxed{\Gamma_c(\eta)=\Gamma_c(1-\eta)}.
\label{eq:eta_symmetry}
\end{equation}
This relation is not a consequence of contact symmetry alone; it relies on the symmetric energy alignment of the full QD--reservoir problem.  It is thus both a useful analytical check and a direct manifestation of the particle--hole symmetry of the critical condition.
The centered-spectrum symmetry therefore separates two effects that are otherwise intertwined: shifting the level center relative to the reservoir window can break the $\eta\leftrightarrow1-\eta$ reflection symmetry, whereas changing the level splitting at fixed centered alignment produces a much weaker modification for the representative parameters considered here.  Appendix~\ref{app:alignment} and Fig.~\ref{fig:App_eta_alignment} provide a direct numerical comparison.

\begin{figure}[t]
\centering
\includegraphics[width=0.45\textwidth]{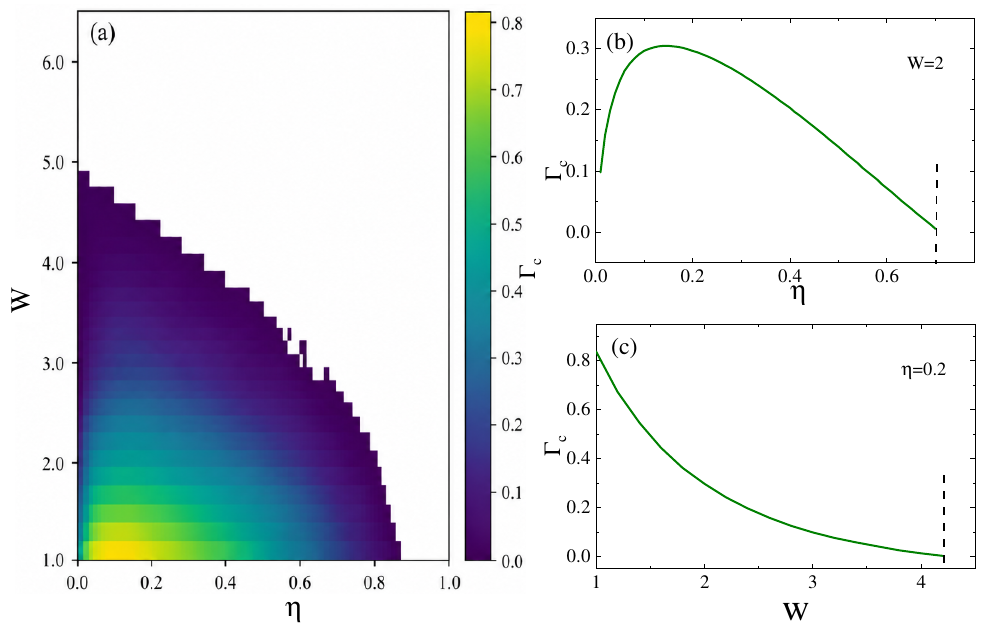}
\caption{Low-bias bandwidth--contact critical landscape for $T_0=0.1$, $V=2$, $\varepsilon_{\up}=0.75$, and $\varepsilon_{\down}=0.25$.  (a) $\Gamma_c(\eta,W)$; only finite positive critical roots are colored.  The uncolored region denotes parameter points for which no finite positive root is assigned in the displayed numerical calculation.  (b) $\Gamma_c$ versus $\eta$ at fixed $W=2$, showing a nonmonotonic dependence on contact partition and termination of the finite-$\Gamma_c$ branch near the right-hand endpoint.  (c) $\Gamma_c$ versus $W$ at fixed $\eta=0.2$; the branch decreases toward $\Gamma_c\to0^+$ at $W_*\simeq4.27$.}
\label{fig:etaW_lowbias}
\end{figure}

\subsection{Low-bias finite-bandwidth landscape}
\label{sec:lowbias_contrast}

The high-bias results above do not imply that voltage alone controls the emergence of the inverted branch.  A particularly instructive contrast is obtained at the much smaller bias $V=2$.  In this regime the nonequilibrium driving window is narrow, so thermal smearing and reservoir spectral selectivity become comparatively more important.  To expose this competition, we lower the background temperature to $T_0=0.1$ and keep the dot levels at $\varepsilon_{\up}=0.75$ and $\varepsilon_{\down}=0.25$.  Figure~\ref{fig:etaW_lowbias} summarizes the resulting critical landscape in the $(\eta,W)$ plane.

Figure~\ref{fig:etaW_lowbias}(a) shows that a finite positive $\Gamma_c$ survives only in a restricted finite-bandwidth region.  The colored domain shrinks continuously as $W$ increases and terminates at an $\eta$-dependent boundary where the finite-$\Gamma_c$ branch approaches the weak-coupling limit.  In particular, the low-bias critical region is concentrated at bandwidths of the same general scale as the applied voltage rather than in the broad-band regime $W\gg V$.  Thus, when the voltage drive is weak, sufficiently strong energy dependence of the reservoir spectra is required to reverse the occupation ordering.  Increasing $W$ progressively removes this spectral selectivity and drives the system toward the wide-band behavior established analytically in Sec.~\ref{sec:wbl_main}.

The two cuts in Figs.~\ref{fig:etaW_lowbias}(b) and \ref{fig:etaW_lowbias}(c) make the roles of contact competition and bandwidth especially transparent.  At fixed $W=2$, $\Gamma_c$ depends nonmonotonically on $\eta$: it first increases from the strongly asymmetric-contact side, reaches a maximum at an intermediate asymmetry, and then decreases toward zero as the terminal contact ratio is approached.  Hence symmetric coupling is not required for the low-bias inverted branch; instead, an appropriate imbalance between the two reservoir contributions can enhance the finite-band spectral filtering.  For the complementary cut $\eta=0.2$, $\Gamma_c$ decreases monotonically with $W$ and reaches the weak-coupling endpoint at a bandwidth of about $W_*\simeq4.27$.  Beyond this endpoint no finite positive root is found for this cut in the displayed numerical calculation.

These low-bias results sharpen the physical interpretation of the critical manifold.  Population inversion requires the combined action of nonequilibrium voltage driving and energy-selective reservoir weighting, while thermal broadening competes with both.  At large bias, the voltage window itself is sufficiently strong that the critical branch remains robust over a broad range of bandwidths and contact partitions.  At low bias, by contrast, the branch becomes much more restrictive: $T_0$ must be sufficiently small compared with the relevant nonequilibrium energy scales, and $W$ cannot be taken much larger than the bias-induced scale if finite-band spectral selectivity is to remain effective.  Contact asymmetry then provides an additional control by changing the relative spectral weights of the two reservoirs.  The low-bias landscape in Fig.~\ref{fig:etaW_lowbias} should therefore be viewed not as a separate mechanism, but as the narrow-driving sector of the same critical manifold $\Gamma_c(V,W,T_0,\eta)$ discussed above.

\section{No-inversion limits and thermal driving}
\label{sec:nogo}

\subsection{Strict wide-band limit for arbitrary contact asymmetry}
\label{sec:wbl_main}

We now establish the strict wide-band no-inversion result for 
the general contact partition introduced in \Sec{sec:voltage_general}.  
Recall that
$\Gamma_{\tL\sigma}=\eta\Gamma$,
and
$\Gamma_{\tR\sigma}=(1-\eta)\Gamma$,
with $0\leq\eta\leq1$ for equal reservoir bandwidths $W_{\tL}=W_{\tR}=W$. 
 Taking the strict limit $W\to\infty$ in 
\Eq{eq:GLdefs}, one has $h_{\alpha}(\omega)\to1$, $G_\eta(\omega)\to \eta+(1-\eta)=1$, and
$L_\eta(\omega)\to0$, 
whereas the nonequilibrium distribution of \Eq{eq:fneq_eta_voltage} retains the contact partition,
\begin{equation}
f_{\rm neq}(\omega)\to f_{\rm neq}^{\rm WBL}(\omega;\eta)
\equiv \eta f_{\tL}(\omega)+(1-\eta)f_{\tR}(\omega).
\label{eq:fneq_WBL_eta}
\end{equation}
The total WBL linewidth is independent of $\eta$,
$\Gamma_{\sigma}^{\rm WBL}
=\Gamma_{\tL\sigma}+\Gamma_{\tR\sigma}=\Gamma$,
and the dispersive shift vanishes $\Lambda_{\alpha\sigma}(\omega)=0$.  
Consequently the calibrated local levels reduce to the bare levels, $\widetilde\varepsilon_\sigma\to\varepsilon_\sigma$, while the stationary occupation becomes
\begin{equation}
 n_{\sigma}^{\rm WBL}(\Gamma,\eta)
\!=\!\int_{-\infty}^{\infty}\frac{d\omega}{2\pi}
\frac{\Gamma f_{\rm neq}^{\rm WBL}(\omega;\eta)}{(\omega-\varepsilon_{\sigma})^2+(\Gamma/2)^2}.
\label{eq:nWBL}
\end{equation}

Introduce the positive normalized Lorentzian kernel
\begin{equation}
K_{\Gamma}(x)
=\frac{1}{2\pi}\frac{\Gamma}{x^2+(\Gamma/2)^2},
\qquad
\int_{-\infty}^{\infty}dx\,K_{\Gamma}(x)=1.
\label{eq:KGamma}
\end{equation}
Equation~\eqref{eq:nWBL} can then be written as the convolution
\begin{equation}
 n^{\rm WBL}(\varepsilon;\eta)
=\int_{-\infty}^{\infty}du\,K_{\Gamma}(u)
 f_{\rm neq}^{\rm WBL}(u+\varepsilon;\eta).
\label{eq:nWBL_convolution}
\end{equation}
For finite positive reservoir temperatures, each Fermi function is strictly decreasing,
\begin{equation*}
\frac{d f_\alpha(\omega)}{d\omega}
=-\beta_\alpha f_\alpha(\omega)[1-f_\alpha(\omega)]<0.
\end{equation*}
Since $0\leq\eta\leq1$, Eq.~\eqref{eq:fneq_WBL_eta} is a convex combination of two strictly decreasing functions and therefore
\begin{equation}
\frac{d f_{\rm neq}^{\rm WBL}(\omega;\eta)}{d\omega}
=\eta f'_{\tL}(\omega)+(1-\eta)f'_{\tR}(\omega)<0.
\label{eq:fneq_WBL_monotone}
\end{equation}
Differentiating Eq.~\eqref{eq:nWBL_convolution} gives
\begin{align}
\frac{\partial n^{\rm WBL}(\varepsilon;\eta)}{\partial\varepsilon}
&=\int_{-\infty}^{\infty}du\,K_{\Gamma}(u)
\frac{d f_{\rm neq}^{\rm WBL}(u+\varepsilon;\eta)}{d\varepsilon}\notag
<0.
\label{eq:WBL_monotonicity}
\end{align}
Hence the WBL occupation is strictly decreasing with the level energy for any fixed contact partition.  Because $\varepsilon_{\up}>\varepsilon_{\down}$,
\begin{equation}
\boxed{
 n_{\up}^{\rm WBL}(\Gamma,\eta)
< n_{\down}^{\rm WBL}(\Gamma,\eta)},
\qquad
(\ 0\leq\eta\leq1),
\label{eq:noCrossWBL_main}
\end{equation}
or equivalently $\Delta n^{\rm WBL}(\Gamma,\eta)<0$.  Therefore no finite positive critical coupling $\Gamma_c$ exists in the strict WBL for arbitrary contact asymmetry.

This generalized result clarifies the finite-band mechanism seen in the critical landscapes.  Contact asymmetry alone cannot sustain population inversion once the reservoir spectral weights become energy independent.  At finite bandwidth, by contrast, $h_{\tL}(\omega)$ and $h_{\tR}(\omega)$ are energy dependent, so changing $\eta$ reshapes the effective reservoir weighting in Eq.~\eqref{eq:fneq_eta_voltage}.  The low-bias inversion region of Fig.~\ref{fig:etaW_lowbias} should therefore be attributed to the combined action of contact asymmetry and finite-band spectral selectivity, rather than to contact asymmetry by itself.

\subsection{Pure thermal driving with proportional spectra}
\label{sec:thermal_no_inversion}

A complementary no-inversion result follows for pure thermal driving
($T_{\tL}\neq T_{\tR}$) when the two reservoir spectra are proportional. 
 Let
$\mu_{\tL}=\mu_{\tR}=\mu_0$,
$W_{\tL}=W_{\tR}=W$, 
and retain arbitrary contact asymmetry as in Eq.~\eqref{eq:eta_couplings_main}.  The two hybridizations then have identical energy dependence,
\begin{equation*}
\Gamma_{\tL\sigma}(\omega)=\eta\Gamma h(\omega),
\qquad
\Gamma_{\tR\sigma}(\omega)=(1-\eta)\Gamma h(\omega),
\end{equation*}
so that
\begin{equation}
f_{\rm neq}(\omega)
=\eta f_{\tL}(\omega)+(1-\eta)f_{\tR}(\omega).
\label{eq:fneq_thermal_convex}
\end{equation}
For a resonant level with the same total spectral function, the equilibrium occupation $n_{\rm eq}(\varepsilon;T,\mu_0)$ is strictly decreasing with the bare level energy.  This follows from the equilibrium covariance identity
\begin{equation}
\frac{\partial n_{\rm eq}}{\partial\varepsilon}
=-\int_0^{\beta}d\tau\,
\langle\delta\hat n_d(-i\tau)\delta\hat n_d(0)\rangle_{\rm eq}<0.
\label{eq:thermal_monotonicity}
\end{equation}
Consequently,
\begin{equation*}
 n_{\sigma}
=\eta n_{\rm eq}(\varepsilon_{\sigma};T_{\tL},\mu_0)
+(1-\eta)n_{\rm eq}(\varepsilon_{\sigma};T_{\tR},\mu_0),
\end{equation*}
and hence
\begin{equation}
\boxed{ n_{\up}- n_{\down}<0},
\qquad
(\ T_{\tL},T_{\tR}>0).
\label{eq:no_inversion_thermal}
\end{equation}
Thus pure thermal bias cannot produce population inversion when the reservoir spectra are proportional.  If $W_{\tL}\neq W_{\tR}$, the relative reservoir weights become energy dependent and the theorem no longer applies; this does not by itself imply a crossing.

The two no-inversion limits isolate complementary ingredients of the mechanism.  The WBL removes finite-band energy selectivity while retaining voltage bias, whereas proportional thermal spectra remove electrochemical asymmetry while retaining finite bandwidth.  A finite critical coupling therefore requires a suitable combination of nonequilibrium driving and energy-selective reservoir weighting.

\section{Summary and outlook}
\label{sec:summary}

We have characterized the stationary population-inversion boundary of a spin-resolved quantum dot in a two-reservoir nonequilibrium steady state.  The local single-particle spectrum is calibrated independently from the retarded dynamics, while the stationary occupations determine the state-defined pair $(T_{\tS},\mu_{\tS})$ relative to that spectrum.  For nondegenerate ordered levels, the sign of the local inverse temperature is fixed directly by the occupation ordering, so that the crossing $n_{\up}=n_{\down}$ provides a microscopic and numerically robust criterion for the positive- to negative-temperature boundary.  The resulting critical coupling is a cut through the population-inversion manifold $\Gamma_c(V,W,T_0,\eta)$ rather than a thermodynamic phase-transition point or a localized-bound-state threshold.

The numerical and analytical results identify finite-band spectral selectivity as the key ingredient that cooperates with voltage driving to produce inversion.  Increasing the reservoir bandwidth or the background temperature suppresses the inverted branch, whereas contact asymmetry provides an additional, generally nonmonotonic control through the redistribution of the energy-dependent reservoir weights.  The strict wide-band and proportional-spectrum pure-thermal limits exclude population inversion analytically and thereby sharpen this mechanism.  The quantities $(T_{\tS},\mu_{\tS})$ should be regarded as intrinsic parameters of the reduced QD state relative to the calibrated local spectrum.  A natural next step is to compare them with the operational pair $(T_p,\mu_p)$ measured by a weak floating thermoelectric probe satisfying simultaneous zero particle and heat currents~\cite{Sha16155433}.  Such a comparison will test when the intrinsic state parameters acquire a probe-independent local thermodynamic meaning and will provide a basis for extensions to interacting and Kondo-correlated quantum dots.
\appendix

\section{Retarded dynamics and analytical calibration of the local spectrum}
\label{app:exactdynamics}

The exact reduced dynamics of generalized Fano--Anderson systems has been established in Refs.~\cite{Hua22023141,Jin10083013}.  We therefore do not repeat the exact master equation here.  For the present spin-diagonal model, the stationary thermodynamic construction requires two ingredients from that formalism: the retarded propagator $u_\sigma(t,t_0)$, which fixes the local spectral calibration, and the equal-time correlation function $v_\sigma(t)$, whose long-time limit fixes the one-particle occupation.

The instantaneous renormalized single-particle level associated with the retarded sector is~\cite{Hua22023141,Jin10083013}
\begin{equation}
\varepsilon_{\sigma}^{r}(t)
=-{\rm Im}\,\frac{\dot u_{\sigma}(t,t_0)}{u_{\sigma}(t,t_0)}.
\label{eq:epsr_dynamic}
\end{equation}
Accordingly, the stationary level used in Eq.~\eqref{eq:epsr} is $\widetilde\varepsilon_\sigma=\lim_{t\to\infty}\varepsilon^r_\sigma(t)$ whenever the asymptotic limit exists.  The occupation sector is likewise an established result of the exact reduced-dynamics formulation.  For the present spin-diagonal problem,
\begin{equation}
 n_\sigma(t)=\left|u_\sigma(t,t_0)\right|^2 n_\sigma(t_0)+v_\sigma(t),
\label{eq:ntransient_uv}
\end{equation}
and, in the absence of a nondecaying bound-state contribution, $u_\sigma(t\rightarrow\infty,t_0)\to0$ so that $n_\sigma=\lim_{t\to\infty}v_\sigma(t)$~\cite{Hua22023141,Jin10083013}.  Its steady-state nonequilibrium Green-function representation is Eq.~\eqref{eq:nsteady}.  We therefore focus below on the retarded sector that independently calibrates the local spectrum.

For time-independent parameters, the retarded propagator obeys
\begin{equation}
\dot u_{\sigma}(t,t_0)+i\varepsilon_{\sigma}u_{\sigma}(t,t_0)
+\int_{t_0}^{t}dt' \sum_\alpha g_{\alpha\sigma}(t-t')u_{\sigma}(t',t_0)=0,
\label{eq:uEOM}
\end{equation}
with $u_\sigma(t_0,t_0)=1$ and the retarded memory kernel
\begin{equation}
 g_{\alpha\sigma}(t-\tau)=\int_{-\infty}^{\infty}\frac{d\omega}{2\pi}
 \Gamma_{\alpha\sigma}(\omega)e^{-i\omega(t-\tau)}.
\label{eq:galpha_ret}
\end{equation}
For the Lorentzian bath spectral density in Eq.~\eqref{eq:Lorentz}, this kernel can be evaluated exactly.  Writing $\tau=t-t_0\ge0$, one obtains
\begin{equation}
 g_{\alpha\sigma}(\tau)
 =\frac{\Gamma_{\alpha\sigma}W_\alpha}{2}
 e^{-(W_\alpha+i\mu_\alpha)\tau}.
\label{eq:gLorentz_time}
\end{equation}
The Fermi function does not enter the retarded kernel and therefore does not enter the spectral calibration of $\widetilde\varepsilon_\sigma$ directly; it enters the correlation sector and hence the stationary occupation.

To solve Eq.~\eqref{eq:uEOM} analytically, define the Laplace transform
$U_\sigma(s)=\int_0^\infty d\tau\,e^{-s\tau}u_\sigma(\tau)$, with $u_\sigma(0)=1$.  Equation~\eqref{eq:uEOM} then gives
\begin{equation}
 U_\sigma(s)=
 \frac{1}{
 s+i\varepsilon_\sigma+
 \displaystyle\sum_\alpha
 \frac{\Gamma_{\alpha\sigma}W_\alpha/2}
 {s+W_\alpha+i\mu_\alpha}}.
\label{eq:Laplace_u}
\end{equation}
Introducing $s=-iz$, the poles are determined by
\bsube
\begin{equation}
 z-\varepsilon_\sigma-\Sigma^r_\sigma(z)=0,
\label{eq:pole_general}
\end{equation}
where
\begin{equation}
\Sigma^r_{\alpha\sigma}(z)=
 \frac{\Gamma_{\alpha\sigma}W_\alpha}
 {2\left(z-\mu_\alpha+iW_\alpha\right)},
\label{eq:selfenergy_complex}
\end{equation}
\esube
and $\Sigma^r_\sigma=\sum_\alpha\Sigma^r_{\alpha\sigma}$.  Its restriction to $z=\omega+i0^+$ reproduces Eqs.~\eqref{eq:selfenergy} and \eqref{eq:LambdaLorentz}.

For two reservoirs, Eq.~\eqref{eq:pole_general} is exactly the cubic equation
\begin{align}
0=P_\sigma(z)={}&(z-\varepsilon_\sigma)
(z-\mu_{\tL}+iW_{\tL})(z-\mu_{\tR}+iW_{\tR})
\nonumber\\
&-\frac{\Gamma_{\tL\sigma}W_{\tL}}{2}
(z-\mu_{\tR}+iW_{\tR})
\nonumber\\
&-\frac{\Gamma_{\tR\sigma}W_{\tR}}{2}
(z-\mu_{\tL}+iW_{\tL}),
\label{eq:pole_cubic}
\end{align}
with three roots $z_{\sigma j}$ ($j=1,2,3$).  For the pure-voltage parametrization used in Sec.~\ref{sec:voltage_general}, namely Eqs.~\eqref{eq:symmetric_bias} and \eqref{eq:eta_couplings_main} with $W_{\tL}=W_{\tR}=W$, Eq.~\eqref{eq:pole_cubic} reduces to
\begin{equation*}
(z-\varepsilon_\sigma)\!\Big[(z+iW)^2- \frac{V^2}{4}\Big]
-\frac{\Gamma W}{2}\!
\Big[z+iW+(2\eta-1)\frac{V}{2}\Big]\!=\!0.
\label{eq:pole_voltage}
\end{equation*}
For symmetric contacts, $\eta=1/2$, this becomes
\begin{equation}
(z-\varepsilon_\sigma)\left[(z+iW)^2-\frac{V^2}{4}\right]
-\frac{\Gamma W}{2}(z+iW)=0.
\label{eq:pole_voltage_symmetric}
\end{equation}
For simple poles the retarded propagator can be written as
\begin{equation}
 u_\sigma(\tau)=\sum_{j=1}^{3}
 Z_{\sigma j}e^{-iz_{\sigma j}\tau},
\label{eq:u_poles}
\end{equation}
with
\begin{equation}
Z_{\sigma j}=\left[
 1-\left.\frac{\partial\Sigma^r_\sigma(z)}{\partial z}
 \right|_{z=z_{\sigma j}}
 \right]^{-1}.
\label{eq:pole_residue}
\end{equation}
For a stable open system, $\operatorname{Im}z_{\sigma j}<0$.  If a unique pole $z_{\sigma *}$ has the largest imaginary part (i.e., is closest to the real axis), it controls the long-time decay,
$u_\sigma(\tau)\sim Z_{\sigma *}e^{-iz_{\sigma *}\tau}$ as $\tau\to\infty$.  Consequently, Eq.~\eqref{eq:epsr} becomes
\begin{equation}
 \boxed{
 \widetilde\varepsilon_\sigma
 =-\lim_{t\to\infty}{\rm Im}\,
 \frac{\dot u_\sigma(t,t_0)}{u_\sigma(t,t_0)}
 ={\rm Re}\,z_{\sigma *}}
 .
\label{eq:epsren_pole}
\end{equation}
Thus, for the Lorentzian finite-band model, the renormalized local level can be obtained directly from the real part of the dominant retarded pole, without an explicit long-time propagation of Eq.~\eqref{eq:uEOM}.  The corresponding decay rate is $\kappa_\sigma=-{\rm Im}\,z_{\sigma *}$.

In the weak-coupling regime the dominant pole satisfies
\bsube
\begin{equation}
 z_{\sigma *}=\varepsilon_\sigma
 +\Sigma^r_\sigma(\varepsilon_\sigma)+O(\Gamma^2),
\label{eq:pole_weak}
\end{equation}
so that
\begin{equation}
 \widetilde\varepsilon_\sigma
 =\varepsilon_\sigma
 +\sum_\alpha\Lambda_{\alpha\sigma}(\varepsilon_\sigma)
 +O(\Gamma^2).
\label{eq:epsren_weak}
\end{equation}
\esube
This last relation is a weak-coupling approximation only; the exact finite-coupling result is Eq.~\eqref{eq:epsren_pole}, obtained from the full complex pole rather than from a real-frequency self-consistency condition.

\section{Thermodynamic consistency and local response functions}
\label{app:thermo_checks}

For completeness, we collect several thermodynamic identities associated with the fitted local Gibbs family of Sec.~\ref{sec:state}.  These relations are evaluated at fixed calibrated local spectrum $H_{\tS}^{\rm loc}$ and therefore provide internal consistency checks on the state parametrization; they should not be interpreted as independent evidence of local equilibrium.

Using the local grand partition function $Z_{\tS}$ in Eq.~\eqref{eq:ZS}, the internal energy and entropy in Eq.~\eqref{eq:USN} can equivalently be written as
\begin{subequations}\label{US-check}
\begin{align}
U_{\tS}&=-\left(\frac{\partial\ln Z_{\tS}}{\partial\beta_{\tS}}\right)_{\mu_{\tS},H_{\tS}^{\rm loc}}
+\mu_{\tS}N_{\tS},\\
S_{\tS}&=\frac{U_{\tS}-\mu_{\tS}N_{\tS}}{T_{\tS}}
+k_{\tB}\ln Z_{\tS}
\nonumber\\
&=k_{\tB}\beta_{\tS}^{2}
\left(\frac{\partial\Omega_{\tS}}{\partial\beta_{\tS}}\right)_{\mu_{\tS},H_{\tS}^{\rm loc}},
\end{align}
\end{subequations}
where
\begin{equation}
\Omega_{\tS}=-k_{\tB}T_{\tS}\ln Z_{\tS}
=F_{\tS}-\mu_{\tS}N_{\tS}
\end{equation}
is the local grand potential.  Equations~\eqref{US-check} reproduce the definitions used in the main text once Eqs.~\eqref{eq:betaS} and \eqref{eq:muS} are imposed.

The same Gibbs family also defines useful local response functions.  Introducing
\begin{equation}
w_{\sigma}=n_{\sigma}(1-n_{\sigma}),
\qquad
\xi_{\sigma}=\widetilde\varepsilon_{\sigma}-\mu_{\tS},
\end{equation}
the heat capacity at fixed chemical potential and fixed calibrated spectrum is
\begin{align}
C_{\mu_{\tS}}
&=\left[\frac{\partial(U_{\tS}-\mu_{\tS}N_{\tS})}
{\partial T_{\tS}}\right]_{\mu_{\tS},H_{\tS}^{\rm loc}}
\nonumber\\
&=k_{\tB}\sum_{\sigma}
\left(\beta_{\tS}\xi_{\sigma}\right)^2w_{\sigma}
\ge0.
\label{eq:Cmu}
\end{align}
For a constrained variation at fixed mean occupation $N_{\tS}$, one instead obtains
\begin{equation}
C_{N_{\tS}}
=k_{\tB}
\left(\frac{\widetilde\varepsilon_{\up}-\widetilde\varepsilon_{\down}}
{k_{\tB}T_{\tS}}\right)^2
\frac{w_{\up}w_{\down}}{w_{\up}+w_{\down}}
\ge0.
\label{eq:CN}
\end{equation}
The non-negativity of Eqs.~\eqref{eq:Cmu} and \eqref{eq:CN} is a property of the fitted two-mode Gibbs family when its local spectrum is held fixed.  These response functions are therefore distinct from total derivatives taken along a physical parameter trajectory, where $\widetilde\varepsilon_{\sigma}$ itself changes with the dot--lead coupling, bias, bandwidth, or contact partition.

\begin{figure}[b]
\centering
\includegraphics[width=0.45\textwidth]{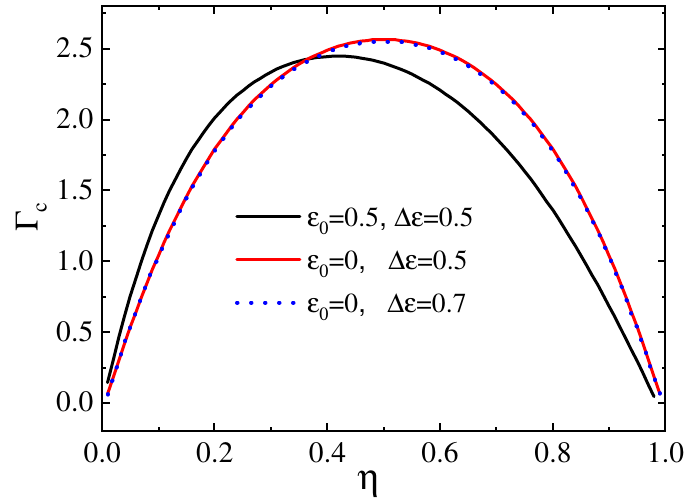}
\caption{Critical coupling $\Gamma_c$ versus contact partition $\eta$ at $V=8$, $W=10$, and $T_0=0.5$ for three representative QD spectra.  The black curve corresponds to $\varepsilon_0=0.5$ and $\Delta\varepsilon=0.5$, the red curve to the centered spectrum $\varepsilon_0=0$ and $\Delta\varepsilon=0.5$, and the blue dotted curve to $\varepsilon_0=0$ and $\Delta\varepsilon=0.7$.  Centering the QD spectrum at $\mu_0=0$ restores the exact reflection symmetry $\Gamma_c(\eta)=\Gamma_c(1-\eta)$, whereas a finite level-center offset breaks that symmetry.  At fixed centered alignment, the two curves with different splittings remain close for the parameters shown.}
\label{fig:App_eta_alignment}
\end{figure}

\section{Energy-reference invariance, level alignment, and contact-reflection symmetry}
\label{app:alignment}

The critical condition depends on physical energy differences rather than on the arbitrary choice of energy zero.  A simultaneous shift of all QD and reservoir energies by the same constant leaves the occupations, the retarded spectrum relative to the reservoirs, and hence $\Gamma_c$ unchanged.  It is therefore the relative level-center alignment $\varepsilon_0-\mu_0$, rather than $\varepsilon_0$ alone, that has physical significance.  In the convention $\mu_0=0$ used in the numerical calculations, this alignment is represented simply by $\varepsilon_0$.

As a representative check, take $V=8$, $W=10$, $T_0=0.5$, and compare spectra with different level centers and splittings.  Changing
\begin{equation}
(\varepsilon_{\up},\varepsilon_{\down})=(0.75,0.25)
\quad\longrightarrow\quad
(0.25,-0.25)
\end{equation}
keeps $\Delta\varepsilon=0.5$ fixed but moves the level center from $\varepsilon_0-\mu_0=0.5$ to the centered value zero.  At symmetric contacts this changes the critical coupling from
\begin{equation}
\Gamma_c=2.39723
\quad\longrightarrow\quad
\Gamma_c=2.56486,
\end{equation}
showing that the inversion boundary is sensitive to the physical alignment of the QD spectrum relative to the bias window even when the spin-level splitting is unchanged.

Figure~\ref{fig:App_eta_alignment} makes the distinction between level alignment and level splitting transparent.  For the centered spectra, $\varepsilon_0=0$, the red and blue curves are symmetric about $\eta=1/2$, in agreement with the exact particle--hole relation in Eq.~\eqref{eq:eta_symmetry}.  By contrast, the off-centered spectrum $\varepsilon_0=0.5$ produces an asymmetric $\Gamma_c(\eta)$ curve and shifts the location of its maximum away from $\eta=1/2$.  Thus the reflection symmetry is controlled by the alignment of the full QD--reservoir problem, not by contact symmetry alone.

The same comparison also shows that the level splitting provides a distinct, but weaker, control direction for the representative centered spectra displayed here.  Increasing $\Delta\varepsilon$ from $0.5$ to $0.7$ at $\varepsilon_0=0$ changes the critical curve only slightly; at symmetric contacts, moving the levels from $(0.25,-0.25)$ to $(0.35,-0.35)$ changes $\Gamma_c$ from $2.56486$ to $2.55137$ under the same conditions.  This near overlap should not be interpreted as a general independence of $\Gamma_c$ from $\Delta\varepsilon$; rather, it shows that for this parameter set the level-center displacement has a substantially larger effect than the indicated change in splitting.

These observations clarify the notation $\Gamma_c(\varepsilon_0,\Delta\varepsilon;V,W,T_0,\eta)$ introduced in Eq.~\eqref{eq:Gammac_general}.  The main critical landscapes keep the QD spectrum fixed so as to isolate the four transport controls $(V,W,T_0,\eta)$.  Appendix~\ref{app:alignment} supplies the complementary spectral check: a uniform energy shift is immaterial, a physical displacement of the level center relative to $\mu_0$ can substantially reshape the contact-asymmetry dependence, and a centered spectrum obeys the exact reflection relation in Eq.~\eqref{eq:eta_symmetry}.

\section*{Data availability}
The numerical data supporting the figures can be reproduced from the equations and parameters given in this article.  The numerical data and scripts used to generate the figures are available from the corresponding author upon reasonable request.

\begin{acknowledgments}
OpenAI ChatGPT (GPT-5.6 Sol) was used to assist with manuscript organization, language editing, algebraic checks, and numerical-code development.  The authors reviewed and verified the resulting text, derivations, numerical results, figures, references, and scientific conclusions.
\end{acknowledgments}

\end{document}